\documentclass[11pt,a4paper]{article}

\usepackage{jheppub}

\usepackage[scr=boondox]{mathalpha}
\usepackage{array}
\usepackage{graphicx}
\usepackage{mathtools}
\usepackage{wasysym}
\usepackage{slashed}
\usepackage{bbm}
\usepackage{bm}
\usepackage{multirow}
\usepackage{booktabs}
\usepackage{orcidlink}
\usepackage[normalem]{ulem}

\usepackage[caption=false]{subfig}
\usepackage{svg}
\usepackage{tikz}
\usepackage[compat=1.1.0]{tikz-feynman}
\usepackage[compat=1.1.0]{tikz-feynhand}
\usetikzlibrary{plotmarks, shapes}

\newcommand{\dd}{\mathrm{d}}

\allowdisplaybreaks

\title{\boldmath{$P$}-wave isobars in the infinite-volume unitary approach and their analytic continuation}

\author[a]{Tao-Ran Hu\,\orcidlink{0009-0003-9720-0171}}

\affiliation[a]{
    Facility for Rare Isotope Beams and Department of Physics and Astronomy,\\Michigan State University, East Lansing, Michigan 48824, USA}

\emailAdd{hutaoran@msu.edu}

\abstract{
In the infinite-volume unitary approach to three-body scattering, a vector isobar samples a range of invariant masses as the spectator momentum varies. We show how the choice of mass in its longitudinal polarization vector affects both unitarity and analytic continuation. For a helicity-independent propagator with a pure $P$-wave self-energy, the decay vertices in the one-particle-exchange kernel must reproduce the same two-body discontinuity for all three helicities. If the polarization vector is defined with the nominal mass $M$, this condition fails for a moving pair of invariant mass $\sqrt{\sigma}\ne M$. For equal constituent masses, the longitudinal cut has the wrong normalization. For unequal masses, its leading threshold behavior can change from $k^3$ to $k$, where $k$ is the relative momentum in the pair rest frame. Using $\sqrt{\sigma}$ in place of $M$ restores the required discontinuity but makes the polarization vector singular at $\sigma=0$. In the $\pi\rho$ system, we show where a fixed spectator contour encounters this singularity during analytic continuation. We avoid it by varying the spectator-momentum cutoff with energy so that the integration ends at the two-body threshold. The complex $\pi\rho$ branch point remains, and one-particle-exchange singularities may still require contour deformations. Changing the cutoff also requires a refit of the short-range interaction for quantitative applications.
}

\begin{document}

\maketitle

\section{Introduction}
\label{sec:introduction}

Many hadron resonances decay into three particles through a resonant pair. Rescattering and threshold singularities can produce peaks in the lineshape, making it difficult to tell which peaks correspond to resonance poles~\cite{Guo:2019twa, JPAC:2021rxu, Liu:2024uxn, Doring:2025sgb}. Three-body effects also enter the description of near-threshold states such as the $X(3872)$~\cite{Belle:2003nnu, Baru:2011rs, LHCb:2013kgk} and $T_{cc}^+$~\cite{LHCb:2021vvq, LHCb:2021auc, Du:2021zzh, Lin:2022wmj, Zhang:2024dth, Hansen:2024ffk, Dawid:2024dgy, Dawid:2025wsn}. In these systems, the $D\bar D^*$ and $DD^*$ channels couple to $D\bar D\pi$ and $DD\pi$, respectively, through the decay of the vector meson. To locate the poles, one must account for the unstable constituent both on the physical axis and in the continuation of the amplitude to unphysical Riemann sheets.

For different formulations of three-body scattering and the relations among them, see Refs.~\cite{Aitchison:1966lpz, Aitchison:2015jxa, Hansen:2019nir, Jackura:2019bmu, Blanton:2020jnm, Mai:2021lwb, Meissner:2022cbi, Zhang:2026eez}. We work in the spectator-isobar representation of the infinite-volume unitary (IVU) approach~\cite{Mai:2017vot}. One particle is placed on shell as the spectator. A dressed propagator describes the interacting pair, or isobar, and an integral equation sums its repeated interactions with the spectator. Three-body unitarity requires the decay vertices in the one-particle-exchange (OPE) kernel to reproduce the two-body discontinuity of the isobar propagator.

Applications of IVU include the $a_1(1260)$ in the $\pi\rho$ channel~\cite{Sadasivan:2020syi, Sadasivan:2021emk}, the three-kaon system and its relation to the $K(1460)$~\cite{Doring:2025phq}, and the $f_1(1285)$ and $f_1(1420)$ in the $K\bar K\pi$ system~\cite{Hu:2026gbf}. Coupled-channel studies have investigated how final-state interactions affect triangle singularities and have proposed that a triangle singularity alone can account for the $a_1(1420)$~\cite{Feng:2024wyg, Sakthivasan:2024uwd, Sakthivasan:2026lhq}. In the baryon sector, IVU has also been applied to the Roper resonance~\cite{Wu:2026xqj}. Its finite-volume counterpart connects these studies to lattice QCD~\cite{Mai:2017bge, Doring:2018xxx}, with applications to the $a_1(1260)$, $\omega$ and $\pi(1300)$ resonances~\cite{Mai:2021nul, Yan:2024gwp, Yan:2025mdm}.

Several of these systems involve vector isobars such as the $\rho$ and $K^*$. Both decay into two pseudoscalar mesons in a $P$ wave. Their polarization vectors appear explicitly in the decay vertices.

Which mass should enter the longitudinal polarization vector? In previous IVU calculations, this vector has commonly been defined using a fixed nominal isobar mass, even though the invariant mass of the pair varies with the spectator momentum. We show that for a helicity-independent propagator with a pure $P$-wave self-energy, defining the longitudinal polarization vector with the pair invariant mass satisfies the unitarity condition. Using the nominal mass instead generally changes the longitudinal cut for a moving pair. For equal constituent masses, only the normalization changes. For unequal masses, the vertex acquires an angle-independent term that can change the leading power of the relative momentum at threshold. The numerical impact on observables may nevertheless be small if the amplitude is dominated by the two-body resonance region.

The choice of mass also affects the search for three-body poles. As the total energy moves into the complex plane, the spectator contour must avoid the moving singularities of the two-body propagator and the OPE kernel~\cite{Hetherington:1965zza, Aaron:1966zz, Brayshaw:1968yia, Cahill:1971ddy, Schmid:1974}. Using the pair invariant mass $\sqrt{\sigma}$ adds a singularity at $\sigma=0$. With a fixed spectator-momentum cutoff, the integration can extend far enough below the two-body threshold to reach this point. Whether this obstructs a pole search depends on the contour and the pole position. For example, the fixed contour used in Ref.~\cite{Sadasivan:2021emk} still allows access to the $a_1(1260)$ pole.

We address this problem by letting the spectator-momentum cutoff vary with the squared total energy $s$. We choose the cutoff so that the pair reaches its threshold at the end of the integration. This is the physical integration range used in the $B$-matrix formulation~\cite{Jackura:2018xnx, Dawid:2020uhn}. In IVU, the same choice allows us to use invariant-mass polarization vectors and keep the contour away from $\sigma=0$. OPE singularities still constrain its shape. We use the $\pi\rho$ system to show how each choice of polarization and cutoff affects the domain of analytic continuation. Since the integration range enters the dynamics, comparing physical predictions would require refitting the short-range interactions.

Section~\ref{sec:pwave_unitarity} derives the unitarity condition for each helicity. Section~\ref{sec:analytic_continuation} describes the continuation for fixed and moving cutoffs, and Sec.~\ref{sec:numerical_a1} compares them numerically in the $a_1(1260)$ channel. We summarize our results in Sec.~\ref{sec:summary}. Appendix~\ref{app:cutoff_matching} shows how to adjust the short-range interaction when the cutoff changes.

\section{{\boldmath$P$}-wave isobars in the IVU framework}
\label{sec:pwave_unitarity}

We start from the spectator-isobar equation and derive the condition that the decay vertex must satisfy on the two-body cut. The key step is to evaluate the longitudinal vertex in the rest frame of the pair, whose mass need not equal the nominal isobar mass.

With channel and spin indices suppressed, the spectator-isobar amplitude $\mathcal T$ satisfies~\cite{Mai:2017vot}
\begin{align}\label{eq:ivu}
\mathcal T\left(s;\boldsymbol{p}',\boldsymbol{p}\right)&=\mathcal V\left(s;\boldsymbol{p}',\boldsymbol{p}\right)+\int\frac{\mathrm{d}^3\boldsymbol{q}}{(2\pi )^32E_{\boldsymbol{q}}}\mathcal V\left(s;\boldsymbol{p}',\boldsymbol{q}\right)\tau\left(\sigma _{\boldsymbol{q}}\right)\mathcal T\left(s;\boldsymbol{q},\boldsymbol{p}\right),\notag\\
\mathcal V\left(s;\boldsymbol{p}',\boldsymbol{p}\right)&=\mathcal B\left(s;\boldsymbol{p}',\boldsymbol{p}\right)+\mathcal C\left(s;\boldsymbol{p}',\boldsymbol{p}\right),
\end{align}
where $s$ is the squared total energy, $\boldsymbol p$ and $\boldsymbol p'$ are the initial and final spectator momenta, and $\boldsymbol q$ is the intermediate spectator momentum. The kernel is the sum of the OPE term $\mathcal B$ and a short-range three-body interaction $\mathcal C$. The isobar propagator $\tau$ depends on the invariant mass squared of the pair. For a spectator of mass $m_i$, this is
\begin{equation}
\sigma_{\boldsymbol{q},i}=s+m_i^2-2\sqrt{s}E_{\boldsymbol q,i}\,,
\qquad E_{\boldsymbol q,i}=\sqrt{\boldsymbol q^2+m_i^2}.
\end{equation}
Three-body unitarity fixes the long-range part of $\mathcal B$ and relates its on-shell vertices to the discontinuity of $\tau$~\cite{Mai:2017vot}.

For a spin-one $P$-wave isobar composed of two (pseudo)scalar particles with masses $m_1,m_2$ and four-momenta $p_1^\mu,p_2^\mu$, we write
\begin{equation}
Q^\mu=p_1^\mu+p_2^\mu\,,\qquad Q^2=\sigma\,,
\label{eq:Qdef}
\end{equation}
and use the covariant vertex
\begin{equation}
v_\lambda(p_1,p_2)=g\,\epsilon^\mu_\lambda(Q)(p_1-p_2)_\mu\,.
\label{eq:vector_vertex}
\end{equation}
Here $g$ is the decay coupling and $\lambda=0,\pm1$ labels the isobar helicity. We omit isospin and overall normalization factors that cancel in the ratios below. The OPE kernel contains a decay vertex at each end of the exchanged line,
\begin{equation}
\mathcal B_{\lambda'\lambda}\sim
v_{\lambda'}^*\frac{1}{\sqrt s-E_1-E_2-E_3+i0}\,v_\lambda\,,
\label{eq:Bschematic}
\end{equation}
where $E_1,E_2,E_3$ are the energies of the three intermediate particles. The same vertex enters the isobar self-energy. Cutting its two constituent lines gives a phase-space integral over a product of on-shell vertices. If $\tau$ is the same for all helicities, the vertices in $\mathcal B$ must give the same integral for each helicity.

\subsection{Longitudinal polarization in the pair rest frame}

We choose the positive $z$ axis along the spectator momentum in the three-body center-of-mass frame. The isobar then moves along the negative $z$ axis. Writing $q=|\boldsymbol q|$, we have
\begin{equation}
Q^\mu=(E_Q,0,0,-q),\qquad E_Q=\sqrt{q^2+\sigma}\equiv\sqrt s-E_q\,.
\label{eq:Qframe}
\end{equation}
A common choice in previous IVU calculations is to use the nominal isobar mass $M$ in the longitudinal polarization vector~\cite{Sadasivan:2021emk},
\begin{equation}
\epsilon^\mu_{0,M}=\frac{1}{M}(q,0,0,-E_M),
\qquad E_M=\sqrt{q^2+M^2}.
\label{eq:fixed_polarization}
\end{equation}
This vector is orthogonal to the reference momentum $\widetilde Q^\mu=(E_M,0,0,-q)$. For $q\ne0$ and $\sigma\ne M^2$, however, its scalar product with the actual pair momentum is nonzero,
\begin{equation}
Q\cdot\epsilon_{0,M}=\frac{q}{M}(E_Q-E_M)\neq0\,.
\label{eq:nontransverse}
\end{equation}
As also noted in Appendix~A of Ref.~\cite{Sadasivan:2021emk}, one can use the pair invariant mass in place of $M$. This gives
\begin{equation}
\epsilon^\mu_{0,\sigma}=\frac{1}{\sqrt{\sigma}}(q,0,0,-E_Q),
\label{eq:sigma_polarization}
\end{equation}
which satisfies
\begin{equation}
Q\cdot\epsilon_{0,\sigma}=0\,,\qquad \epsilon_{0,\sigma}^2=-1\,.
\label{eq:sigma_transverse}
\end{equation}
Together with the two transverse helicities, it obeys the completeness relation
\begin{equation}
\sum_{\lambda=-1}^{1}\epsilon^\mu_{\lambda,\sigma}(Q)\epsilon^{\nu*}_{\lambda,\sigma}(Q)
=-g^{\mu\nu}+\frac{Q^\mu Q^\nu}{\sigma}.
\label{eq:sigma_completeness}
\end{equation}
The sum projects onto the subspace orthogonal to $Q^\mu$, as in the higher-spin construction of Ref.~\cite{Aaron:1968aoz}. The two prescriptions coincide for an isobar at rest or at $\sigma=M^2$.

The difference is easiest to see in the rest frame of the pair. For real $\sigma$ above threshold, we have $Q^{*\mu}=(\sqrt{\sigma},\bm0)$ and $p_{1,2}^{*\mu}=(E_{1,2}^*,\pm\bm k)$. We also use a star to denote polarization vectors boosted to this frame. The relative momentum and energy difference are
\begin{equation}
k=\frac{\lambda^{1/2}(\sigma,m_1^2,m_2^2)}{2\sqrt{\sigma}},
\qquad \Delta E\equiv E_1^*-E_2^*=\frac{m_1^2-m_2^2}{\sqrt{\sigma}},
\label{eq:kdeltaE}
\end{equation}
with $\lambda(x,y,z)=x^2+y^2+z^2-2xy-2yz-2zx$ denoting the Källén function. The invariant-mass polarization vector becomes purely spatial,
\begin{equation}
\epsilon_0^{*\mu}=(0,0,0,-1),
\label{eq:physical_rest_pol}
\end{equation}
and yields the pure $P$-wave vertex
\begin{equation}
v_{0,\sigma}(p_1^*,p_2^*)=2gk\cos\theta\,,
\label{eq:purepvertex}
\end{equation}
where $\theta$ is the angle between $\bm k$ and the positive $z$ axis in the pair rest frame. Squaring the vertex gives two powers of $k$. Two-body phase space supplies a third, so the discontinuity starts as $k^3$.

This is the threshold behavior built into the two-body input. For example, the $\rho$ propagator in the $a_1(1260)$ analysis of Ref.~\cite{Sadasivan:2021emk} uses the projected vertex
\begin{equation}
\widetilde v_\rho(k)=\sqrt{\frac{16\pi}{3}}\,g_{\rho\pi\pi}k\,,
\label{eq:rho_projected_vertex}
\end{equation}
while the $K^*$ propagator in Refs.~\cite{Feng:2024wyg, Hu:2026gbf, Sakthivasan:2026lhq} uses
\begin{equation}
\widetilde v_{K^*}(k)=\sqrt{\frac{16\pi}{3}}\,g_{K^*K\pi}k\,.
\label{eq:kstar_projected_vertex}
\end{equation}
Both vertices are linear in the relative momentum in the pair rest frame.

We now boost the fixed-mass vector in Eq.~\eqref{eq:fixed_polarization} to the same frame. With $\beta=-q/E_Q$ and $\gamma=E_Q/\sqrt{\sigma}$, we find
\begin{equation}
\epsilon_{0,M}^{*\mu}=(A,0,0,-B),
\label{eq:ABdef}
\end{equation}
where
\begin{align}
A&=\frac{q(E_Q-E_M)}{M\sqrt{\sigma}}
=\frac{q(\sigma-M^2)}{M\sqrt{\sigma}(E_Q+E_M)},
\label{eq:Adef}\\
B&=\frac{E_QE_M-q^2}{M\sqrt{\sigma}},
\label{eq:Bdef}
\end{align}
and normalization implies
\begin{equation}
B^2-A^2=1\,.
\label{eq:ABidentity}
\end{equation}
The corresponding decay vertex reads
\begin{equation}
v_{0,M}=g\left(A\Delta E+2Bk\cos\theta\right).
\label{eq:fixed_vertex_rest}
\end{equation}
The spatial component rescales the $P$ wave by $B$. The time component contributes an angle-independent term, $gA\Delta E$, whenever the two masses differ and $A\ne0$. The boost leaves the transverse polarizations unchanged.

\subsection{The unitarity condition for each helicity}

The interference term is odd in $\cos\theta$ and vanishes upon angular integration. Denoting the projected pure $P$-wave vertex by $\widetilde v$, we obtain
\begin{align}
\int\dd\Omega\,|v_{0,M}|^2
&=4\pi g^2A^2\Delta E^2+\frac{16\pi}{3}g^2B^2k^2,\notag\\
\int\dd\Omega\,|v_{0,\sigma}|^2
&=\frac{16\pi}{3}g^2k^2=\widetilde v^2.
\end{align}
The common phase-space factor cancels in the ratio of the longitudinal cut from the fixed-mass vertices to the pure $P$-wave cut,
\begin{equation}
R(\sigma,q)\equiv
\frac{\int\dd\Omega\,|v_{0,M}|^2}{\int\dd\Omega\,|v_{0,\sigma}|^2}
=B^2+\frac{3A^2\Delta E^2}{4k^2}
=1+A^2\left(1+\frac{3\Delta E^2}{4k^2}\right).
\label{eq:Rgeneral}
\end{equation}
In the helicity basis $\lambda=+1,0,-1$, the cut generated by the fixed-mass vertices is consequently proportional to
\begin{equation}
\begin{pmatrix}
1&0&0\\
0&R&0\\
0&0&1
\end{pmatrix},
\label{eq:helicity_mismatch}
\end{equation}
where we have normalized the transverse entries to unity. A helicity-independent $\tau$ with a pure $P$-wave self-energy can reproduce this matrix only if $R=1$.

To see how this mismatch enters three-body unitarity, consider the discontinuity relation for the isobar propagator in Eq.~(10), or equivalently Eq.~(A.7), of Ref.~\cite{Mai:2017vot}. For a spin-one isobar, the relation in the helicity basis reads\footnote{We use the sign convention of the isobar propagator in Ref.~\cite{Sadasivan:2021emk}, for which $\operatorname{Im}\tau(\sigma+i0)<0$ above threshold. This gives an overall minus sign relative to the discontinuity convention of Ref.~\cite{Mai:2017vot}.}
\begin{equation}
    \tau_{\lambda'\lambda}
    -\tau^\dagger_{\lambda'\lambda}
    =
    -i\sum_{\alpha,\beta}
    \tau^\dagger_{\lambda'\alpha}
    \Phi_{\alpha\beta}
    \tau_{\beta\lambda}\,,
    \label{eq:unitarity_matrix}
\end{equation}
where
\begin{equation}
    \Phi_{\alpha\beta}(\sigma,q)
    =
    \int \dd\Phi_2\,
    v_\alpha^*(p_1,p_2)
    v_\beta(p_1,p_2)
    \label{eq:phase_space_matrix}
\end{equation}
is the two-body phase-space matrix built from the OPE decay vertices. The measure $\dd\Phi_2$ includes the normalization factors in Eq.~\eqref{eq:unitarity_matrix}. We hold the spectator momentum $q$ fixed.

With invariant-mass polarization vectors, the decay is a pure $P$ wave. Rotational invariance in the pair rest frame then gives
\begin{equation}
    \Phi^{(\sigma)}_{\lambda'\lambda}
    =
    \rho_P(\sigma)\,
    \delta_{\lambda'\lambda}\,,
    \qquad
    \rho_P(\sigma)
    \equiv
    \int \dd\Phi_2\,|v_{0,\sigma}|^2.
    \label{eq:unitarity_phase_space_pure}
\end{equation}
For a helicity-independent propagator,
$\tau_{\lambda'\lambda}
=\delta_{\lambda'\lambda}\tau(\sigma)$,
Eq.~\eqref{eq:unitarity_matrix} reduces to
\begin{equation}
    \tau(\sigma)-\tau^*(\sigma)
    =
    -i\,\rho_P(\sigma)|\tau(\sigma)|^2.
    \label{eq:unitarity_scalar_tau}
\end{equation}
The pure $P$-wave input for $\tau$ satisfies this scalar relation.

Using fixed-mass polarization vectors in the OPE kernel instead gives
\begin{equation}
    \Phi^{(M)}(\sigma,q)
    =
    \rho_P(\sigma)
    \begin{pmatrix}
        1 & 0 & 0\\
        0 & R(\sigma,q) & 0\\
        0 & 0 & 1
    \end{pmatrix},
    \label{eq:unitarity_phase_space_fixed}
\end{equation}
in the helicity ordering $(+1,0,-1)$. Inserting this matrix into Eq.~\eqref{eq:unitarity_matrix} and using Eq.~\eqref{eq:unitarity_scalar_tau} for $\tau$, we find the remainder
\begin{align}
    \Delta_{\lambda'\lambda}
    &\equiv
    \tau_{\lambda'\lambda}
    -\tau^\dagger_{\lambda'\lambda}
    +i\left(\tau^\dagger\Phi^{(M)}
    \tau\right)_{\lambda'\lambda}
    \nonumber\\
    &=
    i\,\rho_P(\sigma)|\tau(\sigma)|^2
    \begin{pmatrix}
        0 & 0 & 0\\
        0 & R(\sigma,q)-1 & 0\\
        0 & 0 & 0
    \end{pmatrix}_{\lambda'\lambda}.
    \label{eq:unitarity_violation}
\end{align}
The entire mismatch thus lies in the longitudinal channel and is proportional to $R(\sigma,q)-1$.

In the diagrammatic derivation of Ref.~\cite{Mai:2017vot}, the propagator discontinuity relation enforces the matching of the three-particle cuts involving the isobar self-energy, including topology~(4a) in Fig.~2 of that reference. A nonzero $\Delta_{00}$ means that these cuts fail to match. With invariant-mass polarization vectors, the same pure $P$-wave propagator satisfies the condition for all three helicities.

\subsection{Equal and unequal constituent masses}

Consider first $\rho\to\pi\pi$ in the $a_1(1260)$ channel~\cite{Sadasivan:2021emk}. For equal pion masses, $\Delta E=0$ and
\begin{equation}
R_{\rho\to\pi\pi}=B^2=1+A^2.
\label{eq:Rrho}
\end{equation}
The longitudinal vertex is still proportional to $k\cos\theta$, so the cut still starts as $k^3$. Only its normalization changes. The correction $A^2$ vanishes quadratically as $\sigma$ approaches $M_\rho^2$ at fixed $q$.

For $K^*\to K\pi$, as in the $f_1$ analysis of Ref.~\cite{Hu:2026gbf}, the two particles have different energies even at threshold,
\begin{equation}
\Delta E=\frac{m_K^2-m_\pi^2}{\sqrt{\sigma}},
\label{eq:deltaEKpi}
\end{equation}
and the longitudinal vertex now has an angle-independent term,
\begin{equation}
v_{0,M}^{K^*\to K\pi}
=g_{K^*K\pi}\left(A\frac{m_K^2-m_\pi^2}{\sqrt{\sigma}}+2Bk\cos\theta\right).
\label{eq:Kstar_bad_vertex}
\end{equation}
Equation~\eqref{eq:Rgeneral} then becomes
\begin{equation}
R_{K^*\to K\pi}
=1+A^2\left(1+\frac{3(m_K^2-m_\pi^2)^2}{\lambda(\sigma,m_K^2,m_\pi^2)}\right).
\label{eq:RKstar}
\end{equation}
For a moving isobar the divergence of this ratio at the $K\pi$ threshold reflects different powers of $k$ in the two cuts. A pure $P$-wave vertex vanishes linearly with $k$, so the imaginary part of the $K^*$ self-energy behaves as
\begin{equation}
\operatorname{Im}\Sigma_{K^*}\sim k^3,
\label{eq:pwave_threshold}
\end{equation}
whereas the fixed-mass vertex approaches
\begin{equation}
v_{0,M}^{K^*\to K\pi}\xrightarrow[k\to0]{}
g_{K^*K\pi}A\frac{m_K^2-m_\pi^2}{\sqrt{\sigma}}.
\label{eq:bad_threshold_vertex}
\end{equation}
For a moving $K^*$ with $\sigma\neq M_{K^*}^2$, this limit is nonzero. The longitudinal cut therefore vanishes linearly with $k$, with the single power of $k$ coming from two-body phase space.

A change in the threshold power need not imply a large effect on observables. Equation~\eqref{eq:Adef} shows that $A$ vanishes at the nominal isobar mass. By Eq.~\eqref{eq:Rgeneral}, the correction to the cut is quadratic in $A$ at fixed nonzero $k$. Even for unequal masses, it can therefore be small when the amplitude is dominated by the two-body resonance region. In such cases we do not expect the correction to change the main conclusions of earlier IVU studies, including the identification of three-body poles. Estimating shifts in individual pole positions or observables requires a calculation for each system.

For the helicity-independent pure $P$-wave propagator considered here, the remedy is the replacement
\begin{equation}
M\longrightarrow\sqrt{\sigma},\qquad E_M\longrightarrow E_Q
\label{eq:replacement}
\end{equation}
in the longitudinal polarization vector. This makes the vector transverse to $Q^\mu$ and gives $A=0$, $B=1$, and $R=1$. The replacement also introduces a kinematic singularity. The vector contains $1/\sqrt{\sigma}$, and the projector in Eq.~\eqref{eq:sigma_completeness} contains $1/\sigma$. Since $\sigma$ depends on the spectator momentum, this singularity constrains the choice of integration contour.

\section{Analytic continuation with invariant-mass polarization vectors}
\label{sec:analytic_continuation}

A contour in the spectator momentum $q$ traces out a path in the $\sigma$ plane. The singularities of the isobar propagator and the polarization vectors are easiest to track along this path. We first follow it for a fixed cutoff, then let the cutoff vary with energy.

The OPE kernel $\mathcal B$ imposes separate constraints on the $q$ contour. For recent discussions of its singularities and the required deformations, see Refs.~\cite{Sadasivan:2021emk, Pang:2023jri, Zhang:2024dth, Feng:2024wyg, Hu:2026gbf}. We focus here on $\tau$ and the polarization vectors.

\subsection{Continuation with a fixed cutoff}

We project Eq.~\eqref{eq:ivu} onto states of total angular momentum $J$ and spectator-isobar orbital angular momentum $L$. For a spinless spectator, the total spin $S$ is the isobar spin. In this $JLS$ basis the equation reads
\begin{equation}\label{eq:PWE}
\mathcal T^J\left(s;p',p\right)=\mathcal V^J\left(s;p',p\right)+\int_0^\Lambda\frac{q^2\mathrm{d}q}{(2\pi )^32E_q}\mathcal V^J\left(s;p',q\right)\tau\left(\sigma_q\right)\mathcal T^J\left(s;q,p\right),
\end{equation}
where we again suppress channel indices. At real energies above the three-body threshold, the integration must include every spectator momentum for which the intermediate pair can go on shell, i.e., $\sigma_{q,i}\geq(m_j+m_k)^2$. The smallest cutoff common to all channels is therefore
\begin{equation}
\Lambda_{\min}(s)=\max_{(i,j,k)=\mathrm{cyclic}(1,2,3)}
\frac{\lambda^{1/2}\left(s,m_i^2,(m_j+m_k)^2\right)}{2\sqrt{s}}.
\end{equation}
From now on we take particle~3 as the spectator and write $\sigma(s,q)\equiv\sigma_q$ and $\sigma_{\mathrm{thr}}=(m_1+m_2)^2$. We use $\Lambda_{\min}(s)$ for the minimum cutoff in this channel alone,
\begin{equation}
\Lambda_{\min}(s)=\frac{\lambda^{1/2}\left(s,m_3^2,\sigma_{\mathrm{thr}}\right)}{2\sqrt{s}}.
\label{eq:channel_min_cutoff}
\end{equation}

Suppose we use a single cutoff over the interval $\sqrt{s}\in[\sqrt{s_{\min}},\sqrt{s_{\max}}]$. Since $\Lambda_{\min}(s)$ increases with energy, the smallest possible choice is $\Lambda=\Lambda_{\min}(s_{\max})$. At every lower energy, however, $\sigma(s,\Lambda)<\sigma_{\mathrm{thr}}$. The endpoint can even reach negative $\sigma$ if the interval is wide enough. Thus a fixed cutoff already requires $\tau$ below threshold for real total energies.

\begin{figure}[tb]
\centering
\includegraphics[width=0.92\textwidth]{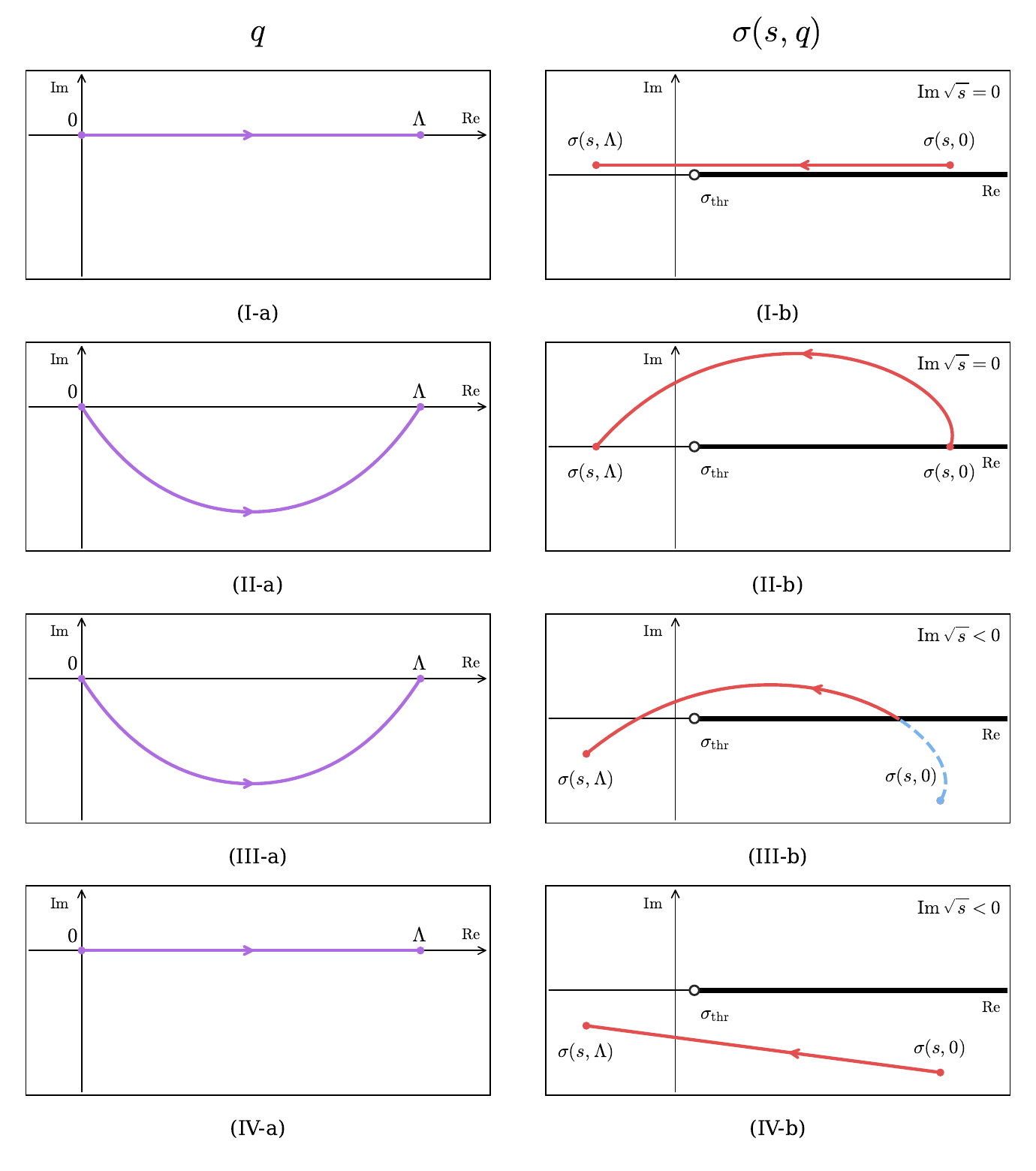}
\caption{Spectator-momentum contours (left) and their images under $\sigma(s,q)$ (right) for a fixed cutoff $\Lambda$. Rows~I and~II show the contours at real energy before and after deformation. Rows~III and~IV show two different sheet assignments at $\operatorname{Im}\sqrt{s}<0$. Only row~III continues the physical amplitude through the three-body cut. The thick black line marks the two-body right-hand cut starting at $\sigma_{\mathrm{thr}}$. Solid red and dashed blue segments lie on the first and second sheets of $\tau$, respectively. Arrows follow the integration from $q=0$ to $q=\Lambda$.}
\label{fig:analytic_continuation}
\end{figure}

Figure~\ref{fig:analytic_continuation} shows how to continue the amplitude with the endpoints $q=0$ and $q=\Lambda$ held fixed. In row~I, $\sqrt{s}$ is real and $q$ runs along the real axis. As $q$ increases, $\sigma(s,q)$ decreases. The $+i0$ prescription places the $\sigma$ path just above the real axis on the first sheet of $\tau$. In row~II, we bend the $q$ contour into the lower half-plane. Its image bends upward in the $\sigma$ plane, sweeping through a region free of first-sheet singularities of $\tau$.

We now lower $\operatorname{Im}\sqrt{s}$ while keeping the deformed $q$ contour fixed (row~III). As the image moves down, the segment that crosses the two-body right-hand cut passes onto the second sheet of $\tau$. The rest stays on the first sheet.

Why is the deformation necessary? If we keep the original real $q$ contour and lower $\operatorname{Im}\sqrt{s}$ at fixed $\operatorname{Re}\sqrt{s}$, the $\sigma$ trajectory sweeps through the two-body branch point. Evaluating $\tau$ on its first sheet throughout, as in row~IV, would then give a three-body amplitude that is discontinuous across the real $\sqrt{s}$ axis. Thus, row~IV cannot be reached from row~I by analytic continuation along this path.\footnote{Row~IV can nevertheless be reached by a different path. Keeping the real $q$ contour fixed, we first move $\sqrt{s}$ to the left until the entire $\sigma$ trajectory lies to the left of the two-body threshold. Since $\sigma(s,0)=(\sqrt{s}-m_3)^2$, this corresponds to moving $\sqrt{s}$ below the three-body threshold. We then move $\sqrt{s}$ downward and back to the right, so that the $\sigma$ trajectory passes around the two-body branch point and reaches the position shown in panel~(IV-b). This continuation stays on the first sheet in $\sqrt{s}$, whereas row~III reaches the second sheet.}

How far can we continue with the contour of row~III? As $\sqrt{s}$ moves deeper into the lower half-plane at fixed $\operatorname{Re}\sqrt{s}$, the image can reach $\sigma=0$. At that point the longitudinal polarization vector and its projector become singular. This particular obstruction is absent with fixed-mass polarization vectors.

If we kept the spectator contour fixed and continued to lower $\operatorname{Im}\sqrt{s}$, the image would subsequently encounter the two-body branch point $\sigma_{\mathrm{thr}}$. This obstruction arises for either choice of polarization. In either case, a further contour deformation is required, taking care to avoid the OPE singularities as well.

\subsection{A moving cutoff at the two-body threshold}

The part of the integral below threshold arises because $\Lambda$ exceeds $\Lambda_{\min}(s)$. We can remove it by choosing $\sigma(s,\Lambda(s))=\sigma_{\mathrm{thr}}$ at each energy. This gives $\Lambda(s)=\Lambda_{\min}(s)$ and the equation
\begin{equation}
\label{eq:PWE_energy_dependent_cutoff}
\mathcal T^J\left(s;p',p\right)=\mathcal V^J\left(s;p',p\right)+\int_0^{\Lambda_{\min}(s)}\frac{q^2\mathrm{d}q}{(2\pi )^32E_q}\mathcal V^J\left(s;p',q\right)\tau\left(\sigma_q\right)\mathcal T^J\left(s;q,p\right).
\end{equation}
Each spectator channel has its own endpoint. To fix the branch of $\Lambda_{\min}(s)$ at complex $s$, we continue from its positive physical value in Eq.~\eqref{eq:channel_min_cutoff}. On the real axis, the integration covers exactly the interval $\sigma_{\mathrm{thr}}\leq\sigma\leq(\sqrt{s}-m_{3})^2$ used in the canonical $B$-matrix formulation and related unitary isobar representations~\cite{Jackura:2018xnx, Mikhasenko:2019vhk, Dawid:2020uhn}. Here we use this range in the IVU equation with invariant-mass polarization vectors and continue the endpoint along with the energy.

A closely related prescription was used in the dispersive analysis of the $a_1(1260)$ in Ref.~\cite{JPAC:2018zwp}. There, the effective $\rho\pi$ phase-space integral extends over the physical range $4m_\pi^2\leq\sigma\leq(\sqrt{s}-m_\pi)^2$. The authors also studied how different integration paths to the moving upper endpoint affect the location of the complex $\rho\pi$ cut. Here we use the same integration range directly in the spectator-isobar integral equation.

The appropriate endpoint depends on the channels one needs to describe. For example, the spectator integral in Ref.~\cite{Dawid:2023jrj} extends to $\sigma=0$ and thus includes $0<\sigma<\sigma_{\mathrm{thr}}$. The two-body amplitude in that work has a bound-state pole in this interval. Retaining the pole allows one to describe scattering of the spectator from the bound state. Here we consider an unstable $P$-wave resonance and restrict the integral at physical energies to pairs that can go on shell.

Even in the absence of a bound state, the omitted interval can contribute to the real part of the amplitude and shift three-body poles. A contour deformation leaves the endpoints fixed. Moving an endpoint changes the integral equation and, at fixed couplings, the model. It can also introduce additional nonanalyticities that are not required by three-body unitarity~\cite{Dawid:2020uhn}. Comparing physical predictions therefore requires a consistent refit of the short-range interactions~\cite{Jackura:2022gib}. Appendix~\ref{app:cutoff_matching} derives the corresponding modification of the short-range kernel. It also shows how a dispersion relation removes the additional threshold nonanalyticity from the loop connecting two short-range interactions without an intervening OPE.

\begin{figure}[tb]
\centering
\includegraphics[width=\textwidth]{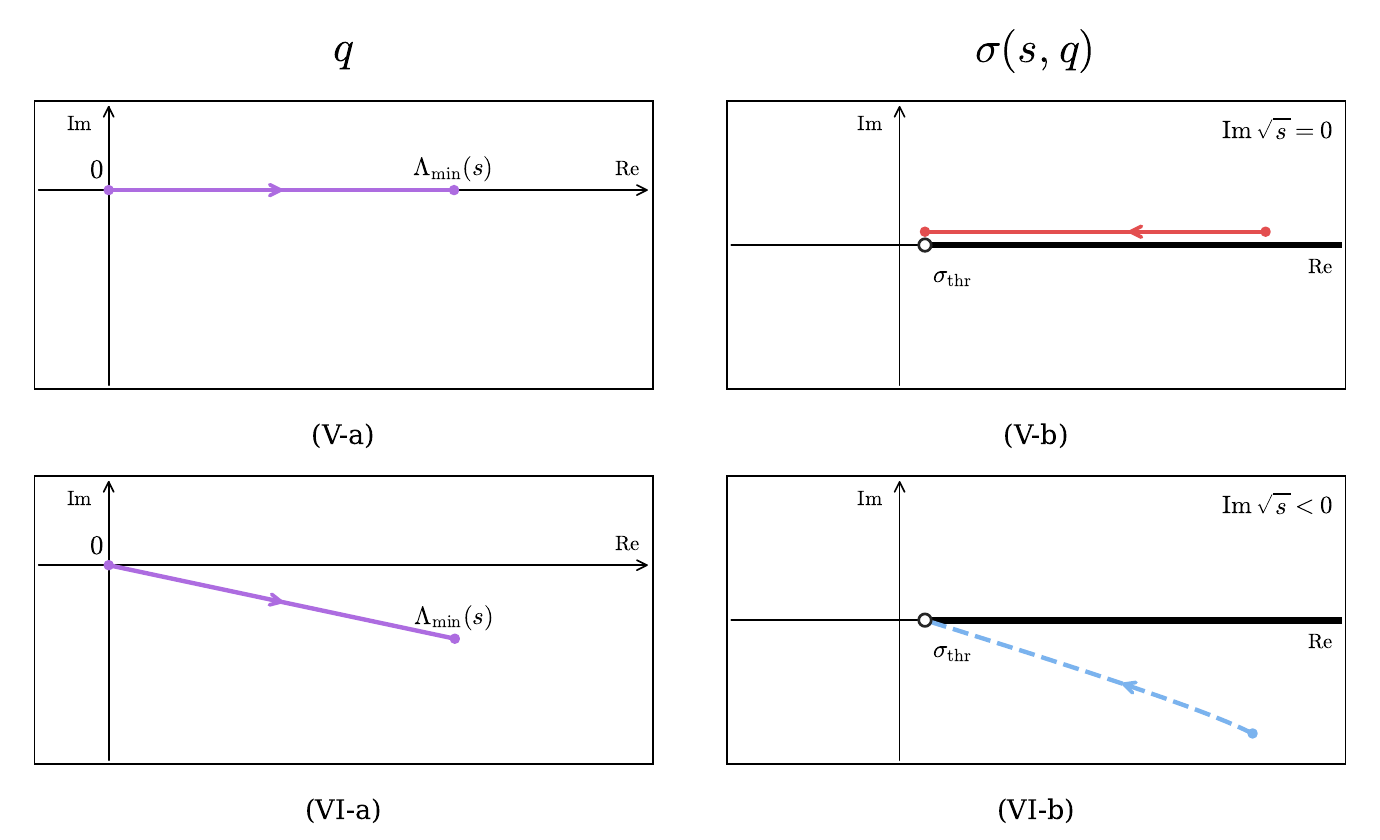}
\caption{Spectator-momentum contours (left) and their images (right) for the energy-dependent cutoff $\Lambda_{\min}(s)$. As the energy moves from the real axis (row~V) into the lower half-plane (row~VI), the endpoint in $q$ moves while $\sigma(s,\Lambda_{\min}(s))=\sigma_{\mathrm{thr}}$ stays fixed. Arrows point from $q=0$ toward $q=\Lambda_{\min}(s)$. The thick black line marks the two-body right-hand cut. Solid red and dashed blue curves lie on the first and second sheets of $\tau$, respectively.}
\label{fig:threshold_continuation}
\end{figure}

Figure~\ref{fig:threshold_continuation} illustrates the advantage of moving the endpoint in $q$. At real energy the image ends at $\sigma_{\mathrm{thr}}$ (row~V). As $\sqrt{s}$ enters the lower half-plane, $\Lambda_{\min}(s)$ moves off the real axis, but its image stays at $\sigma_{\mathrm{thr}}$ (row~VI). The path can now pass onto the second sheet without the branch point crossing its interior. With the subthreshold segment removed, we can also keep the path away from $\sigma=0$.

The straight lines in Fig.~\ref{fig:threshold_continuation} illustrate the motion of the endpoints. In a calculation, poles of $\tau$ and singularities of the OPE kernel may still force us to bend the contour. In particular, an isobar pole at $\sigma_{\mathrm{pole}}$ generates a complex branch point at $\sqrt{s}=m_3+\sqrt{\sigma_{\mathrm{pole}}}$~\cite{Ceci:2011ae, Sadasivan:2021emk}. It arises when the pole reaches the other endpoint, $q=0$, which is common to both cutoff prescriptions. We will see this branch point and the associated $\pi\rho$ cut in the following example.

\section{Numerical illustration in the {\boldmath$a_1(1260)$} channel}
\label{sec:numerical_a1}

We use the $\pi\rho$ model of Ref.~\cite{Sadasivan:2021emk} to compare the regions of the complex $\sqrt{s}$ plane accessible with different spectator contours. As a check, we first reproduced the $\rho$ and $a_1(1260)$ poles and the analytic structure shown in Fig.~9 of that work. For the comparison itself, we set the short-range interaction $\mathcal C$ to zero. This removes the $a_1(1260)$ pole in the fixed-mass calculation and makes the structures due to the contour easier to see. We keep the two-body input and OPE couplings fixed and vary the polarization vectors and the integration endpoint in turn.

\begin{figure}[tb]
\centering
\includegraphics[width=\textwidth]{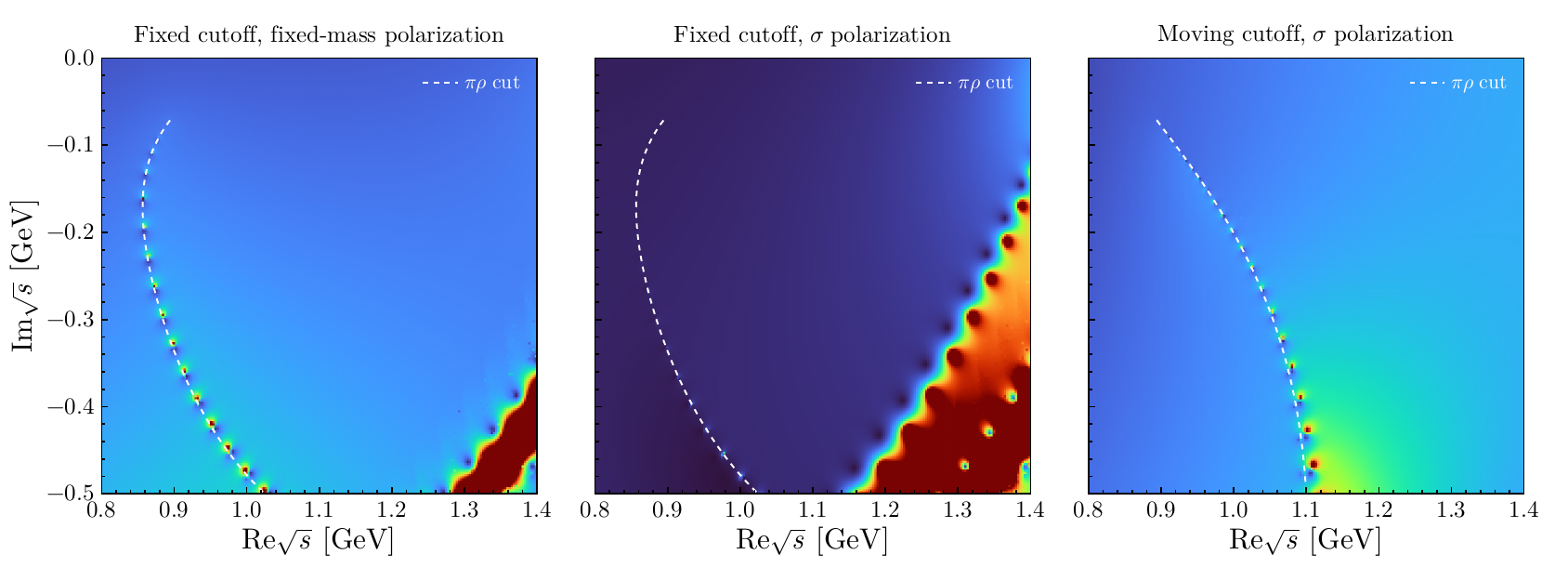}
\caption{Comparison of $|\mathcal T^{J=1}_{00}(s;0,0)|$ in the $\pi\rho$ model with $\mathcal C=0$. The left and middle panels use the same fixed cutoff and contour, with fixed-mass and invariant-mass polarization vectors, respectively. The right panel combines invariant-mass polarization vectors with the moving cutoff $\Lambda_{\min}(s)$. White dashed curves trace the cut from the complex $\pi\rho$ branch point for each contour. The color scale saturates at large amplitudes.}
\label{fig:a1_continuation_comparison}
\end{figure}

All three panels of Fig.~\ref{fig:a1_continuation_comparison} show the modulus of the same $S$-wave spectator-isobar matrix element,
\begin{equation}
\left|\mathcal T^{J=1}_{L'=0,L=0}(s;p'=0,p=0)\right|.
\label{eq:a1_common_probe}
\end{equation}
The left and middle panels use the same fixed cutoff and deformed spectator-momentum contour as in Ref.~\cite{Sadasivan:2021emk}. Only the polarization changes, from the fixed-mass vector on the left to the invariant-mass vector of Eq.~\eqref{eq:sigma_polarization} in the middle. In the middle panel, a new sequence of pole-like structures borders a broad region of strong fluctuations in the lower right. They appear as the image of the contour approaches $\sigma=0$, where the longitudinal polarization vector is singular. The prescription that restores unitarity matching in Sec.~\ref{sec:pwave_unitarity} thus restricts the search for broad poles with this contour.

The left panel also shows fluctuations in the lower right, though over a smaller region. Even without a polarization singularity, the image of the contour can reach the $\pi\pi$ threshold. For a fixed spectator contour $\Gamma_q$, we can locate both obstructions by solving $\sigma(s,q)=\sigma_*$ for the total energy,
\begin{equation}
\sqrt{s}=\sqrt{m_\pi^2+q^2}+\sqrt{\sigma_*+q^2},
\qquad q\in\Gamma_q\,,\qquad \sigma_*\in\{0,4m_\pi^2\},
\label{eq:a1_obstruction_loci}
\end{equation}
with the square roots continued from their physical values. At $\operatorname{Re}\sqrt{s}=1.232~\mathrm{GeV}$, the image reaches $\sigma=0$ at $\operatorname{Im}\sqrt{s}\simeq-0.428~\mathrm{GeV}$ and the $\pi\pi$ threshold at $-0.469~\mathrm{GeV}$. The first obstruction lies closer to the real axis, which explains why the fluctuations extend farther up in the middle panel. OPE singularities can impose further restrictions on the accessible domain, as discussed in Ref.~\cite{Sadasivan:2021emk}. The two loci in Eq.~\eqref{eq:a1_obstruction_loci} therefore do not by themselves determine the full boundary of this domain.

Both fixed-cutoff prescriptions still allow a pole search wherever one can reach the pole continuously on the intended sheet. In particular, the $a_1(1260)$ pole found in Ref.~\cite{Sadasivan:2021emk} lies close to the affected region but outside it. The contour restrictions discussed here therefore leave that extraction intact.

In the right panel we keep the invariant-mass polarization vectors and move the endpoint according to Eq.~\eqref{eq:PWE_energy_dependent_cutoff}. We use a smooth contour along which $|q|$ increases monotonically. Its image stays away from zero and ends at the two-body threshold. The broad regions of fluctuations disappear over the entire window shown. The narrow peaks along the dashed curve have a different origin. The $\rho$ pole generates a complex $\pi\rho$ branch point at $\sqrt{s}=m_\pi+\sqrt{\sigma_\rho}$, where $\sigma_\rho$ denotes the pole position in the $\sigma$ plane. Upon discretization of the spectator integral, the associated cut is represented by a sequence of poles.

The comparison between the left and middle panels isolates the effect of the polarization choice. The right panel illustrates how the moving cutoff extends the domain accessible to analytic continuation while preserving the unitarity matching derived in Sec.~\ref{sec:pwave_unitarity}. A quantitative comparison of the amplitudes would require a consistent refit of the short-range interactions.

\section{Summary and outlook}
\label{sec:summary}

In the IVU equation the same isobar decay enters twice, through the self-energy in the propagator and through the vertices in the OPE kernel. Three-body unitarity requires the two contributions to give the same two-body discontinuity for each helicity. For a helicity-independent propagator with a pure $P$-wave self-energy, this condition is satisfied by using the pair invariant mass $\sqrt{\sigma}$ in the longitudinal polarization vector. The consequences of using the nominal mass depend on the decay channel. For $\rho\to\pi\pi$ with equal pion masses, the longitudinal cut still starts as $k^3$, but its normalization depends on the spectator momentum. For $K^*\to K\pi$, the cut can start as $k$ because the two constituents have different energies even at threshold.

Using $\sqrt{\sigma}$ introduces a singularity at $\sigma=0$. We avoid it by adopting the physical integration range of the $B$-matrix formulation~\cite{Jackura:2018xnx, Dawid:2020uhn}, also used in a related dispersive construction~\cite{JPAC:2018zwp}. As the total energy varies, the upper limit in spectator momentum moves so that the lower limit in $\sigma$ stays at the two-body threshold. In the $\pi\rho$ example this removes the broad regions of fluctuations seen with a fixed cutoff while preserving the complex $\pi\rho$ branch point and cut. The fixed contour of Ref.~\cite{Sadasivan:2021emk} still reaches the $a_1(1260)$ pole.

Two issues remain for quantitative applications. The contour must still avoid OPE singularities, and the short-range interaction must be refitted when the integration range changes. Appendix~\ref{app:cutoff_matching} shows which terms this change induces. A natural next step is to repeat the fits in channels with $\rho$ and $K^*$ isobars and determine how much the extracted pole positions shift. The same procedure can be applied to other channels.

\begin{acknowledgments}

I am deeply grateful to Satoshi Nakamura for first pointing out the inconsistency in the fixed-mass polarization prescription and for many illuminating discussions that motivated this work. I also thank Hai-Long Fu, Feng-Kun Guo, and Xu Zhang for valuable discussions. I acknowledge support from Michigan State University. I used ChatGPT (OpenAI, GPT-6.3 Astra) to assist in checking the analytical derivations and improving the clarity and readability of the manuscript. I take full responsibility for the content of this work.

\end{acknowledgments}

\appendix
\section{Matching short-range interactions for a moving spectator cutoff}
\label{app:cutoff_matching}

We ask how the short-range interaction $\mathcal C$ must change when we replace the fixed cutoff in Eq.~\eqref{eq:PWE} by the moving cutoff in Eq.~\eqref{eq:PWE_energy_dependent_cutoff}. We keep the OPE kernel $\mathcal B$ and the two-body propagator $\tau$ fixed and suppress the total-angular-momentum label. As in Sec.~3.1, we consider a finite energy interval $\sqrt{s}\in[\sqrt{s_{\min}},\sqrt{s_{\max}}]$ and choose the fixed cutoff such that $\Lambda\geq\Lambda_{\min}(s_{\max})$ in each channel. This choice covers the full physical range of spectator momenta throughout the interval.

We first eliminate the interval above $\Lambda_{\min}(s)$ exactly. This preserves the original amplitude, including any unwanted singularities from that interval. We then give a dispersive prescription that uses only the physical two-body input for the spectral function.

\subsection{Exact elimination of the subthreshold region}

Split the intermediate propagation into $\mathcal G_<$ on $[0,\Lambda_{\min}(s)]$ and $\mathcal G_>$ on $[\Lambda_{\min}(s),\Lambda]$. The subscripts refer to spectator momentum. Since $\sigma(s,q)$ decreases with $q$, it is $\mathcal G_>$ that samples the pair below threshold. Each operator includes the measure $q^2\dd q/((2\pi)^3 2E_q)$ and the factor $\tau(\sigma_q)$. Operator products imply integration over the indicated interval and summation over intermediate channels, each with its own $\Lambda_{\min}(s)$. With $\mathcal V=\mathcal B+\mathcal C$, the fixed-cutoff equation becomes
\begin{equation}
 (1-\mathcal V\mathcal G_>)\mathcal T
 =\mathcal V+\mathcal V\mathcal G_<\mathcal T.
\end{equation}
If $1-\mathcal V\mathcal G_>$ is invertible, we can now write the equation entirely on the retained interval as $\mathcal T=\mathcal V_{\rm eff}+\mathcal V_{\rm eff}\mathcal G_<\mathcal T$, with
\begin{align}
 \mathcal V_{\rm eff}&=(1-\mathcal V\mathcal G_>)^{-1}\mathcal V
 \equiv\mathcal B+\mathcal C_{\rm eff}^{\rm exact},\\
 \mathcal C_{\rm eff}^{\rm exact}
 &=\mathcal C+\mathcal V\mathcal G_>(1-\mathcal V\mathcal G_>)^{-1}\mathcal V.
 \label{eq:cutoff_exact}
\end{align}
Keeping $\mathcal B$ fixed assigns all propagation through the eliminated interval to $\mathcal C_{\rm eff}^{\rm exact}$. This includes any singularities associated with the old cutoff or with the subthreshold continuation of $\tau$. For a related transformation of three-body kernels between schemes, see Appendix~C of Ref.~\cite{Jackura:2022gib}. Similarly, replacing two-body interactions by others with the same on-shell amplitudes can induce a three-body force in a Hamiltonian description~\cite{Polyzou:1990hks}. Equation~\eqref{eq:cutoff_exact} also holds at complex energies if the two contours can be joined to recover the original integral on the same sheets.

To separate the contributions induced by OPE, we use the two-potential formalism of Ref.~\cite{Mikhasenko:2019vhk}. We first sum OPE alone in the eliminated interval to obtain $\mathcal B_>$. Between two short-range vertices the system can then propagate directly or undergo any number of exchanges. The sum of these two contributions defines $\widetilde{\mathcal G}_>$,
\begin{equation}
 \mathcal B_>=\mathcal B+\mathcal B\mathcal G_>\mathcal B_>\,,
 \qquad
 \widetilde{\mathcal G}_>=\mathcal G_>+\mathcal G_>\mathcal B_>\mathcal G_>\,.
\end{equation}
Write the short-range kernel as $\mathcal C=f\mathcal D_0f^{\mathsf T}$. The columns of $f$ specify the momentum and channel dependence of the vertices, and $\mathcal D_0$ connects them. The superscript $\mathsf T$ denotes the transpose without complex conjugation. Exchanges before the first and after the last short-range interaction dress the incoming and outgoing vertices, respectively. Summing over the number of short-range insertions, we obtain
\begin{align}
 \Gamma_{\rm out}&=(1+\mathcal B_>\mathcal G_>)f\,,\\
 \Gamma_{\rm in}&=f^{\mathsf T}(1+\mathcal G_>\mathcal B_>),\\
 \mathcal C_{\rm eff}^{\rm exact}
 &=\mathcal B_>-\mathcal B
 +\Gamma_{\rm out}
 \big(\mathcal D_0^{-1}-f^{\mathsf T}\widetilde{\mathcal G}_>f\big)^{-1}
 \Gamma_{\rm in}\,.
 \label{eq:cutoff_two_potential}
\end{align}
The first term in Eq.~\eqref{eq:cutoff_two_potential}, $\mathcal B_>-\mathcal B$, is the induced background. It starts with two exchanges, $\mathcal B\mathcal G_>\mathcal B$. The remaining term has a simple interpretation for both contact interactions and bare states.

For an energy-independent contact interaction, $\mathcal D_0=c$ is the matrix of contact couplings. If $c$ is invertible, propagation between successive contacts shifts the inverse coupling from $c^{-1}$ to $c^{-1}-f^{\mathsf T}\widetilde{\mathcal G}_>f$. For singular $c$, we write the effective coupling as $(1-cf^{\mathsf T}\widetilde{\mathcal G}_>f)^{-1}c$.

For a single bare state of mass $m_0$, $f$ is a column containing the bare couplings and form factors. We set $\mathcal D_0=(s-m_0^2)^{-1}$, so $\mathcal C=ff^{\mathsf T}/(s-m_0^2)$. The same propagation now generates a self-energy $f^{\mathsf T}\widetilde{\mathcal G}_>f$ that enters the denominator with a minus sign. The first correction to each vertex contains one exchange. In the self-energy, the leading OPE correction is $f^{\mathsf T}\mathcal G_>\mathcal B\mathcal G_>f$.

\subsection{Dispersive matching of the direct loop}

We now neglect OPE only in the eliminated interval. In Eq.~\eqref{eq:cutoff_two_potential} the induced background then vanishes, the vertices reduce to $f$ and $f^{\mathsf T}$, and $\widetilde{\mathcal G}_>$ reduces to $\mathcal G_>$. The correction to the inverse coupling or inverse bare propagator thus involves only the direct loop $\mathcal J_>=f^{\mathsf T}\mathcal G_>f$.

Computing $\mathcal J_>$ directly would require precisely the subthreshold values of $\tau$ that we wish to avoid. Instead, following Ref.~\cite{Dawid:2020uhn}, we use a subtracted dispersion relation for the full direct loop. The moving-cutoff equation already generates $\mathcal J_<=f^{\mathsf T}\mathcal G_<f$. We subtract this contribution from the dispersive loop to obtain the correction to the kernel.

Consider the $\pi\rho$ system, where there is no stable two-body bound state. For a real form factor $f_L(q)$ in a partial wave of spectator-isobar orbital angular momentum $L$, the retained loop is
\begin{equation}
 \mathcal J_{<,L}(s)=\int_0^{\Lambda_{\min}(s)}
 \frac{q^2\dd q}{(2\pi)^3 2E_q}\, f_L(q)^2\tau(\sigma_q).
 \label{eq:cutoff_j_less}
\end{equation}
The choice $f_L(q)=(q/m_\pi)^L$, with $m_\pi$ the pion mass, reproduces the momentum factors of Ref.~\cite{Sadasivan:2021emk}. For a matrix element, we replace $f_L(q)^2$ by the product of the two vertex form factors and sum over intermediate channels. We suppress these indices below.

Let $\mathcal J_\Lambda=\mathcal J_<+\mathcal J_>$ denote the direct loop with the original fixed cutoff. We seek a dispersive representation that preserves the discontinuity of $\mathcal J_\Lambda$ across the physical three-pion cut in the energy region of interest, while avoiding singularities associated with the original cutoff and the subthreshold continuation of $\tau$. If the eliminated interval contributes no additional discontinuity, we have
\begin{equation}
\label{eq:cutoff_disc_match}
\operatorname{Disc}\mathcal J_\Lambda(s)
=\operatorname{Disc}\mathcal J_<(s).
\end{equation}
The condition is satisfied, for example, if $\tau$ is real and free of singularities throughout the subthreshold interval sampled by the eliminated region. We therefore use the imaginary part of $\mathcal J_<$ as the spectral input for $s_{\min}<s<s_{\max}$. For the dispersion integral, we extend this choice of spectral function to the entire three-pion cut.

Let $s_{\rm thr}=(3m_\pi)^2$ denote the three-pion threshold and choose a real subtraction point $s_0<s_{\rm thr}$. With $n\geq1$ subtractions and a real polynomial $P_{n-1}$ of degree at most $n-1$, we define
\begin{align}
 \mathcal J_{\rm disp}^{\rm I}(s)
 &=P_{n-1}(s)+\frac{(s-s_0)^n}{\pi}
 \int_{s_{\rm thr}}^{+\infty}\dd s'\frac{\operatorname{Im}\mathcal J_<^{\rm I}(s'+i0)}
 {(s'-s)(s'-s_0)^n},\\
 \mathcal J_{\rm match}(s)&=\mathcal J_{\rm disp}(s)-\mathcal J_<(s).
 \label{eq:cutoff_j_match}
\end{align}
The superscript $\mathrm I$ denotes the first sheet in $s$. The spectral function in the first line is evaluated on the upper rim of the physical three-pion cut. By Eq.~\eqref{eq:cutoff_j_less}, it requires $\tau$ only at real $\sigma\geq\sigma_{\rm thr}$. In Eq.~\eqref{eq:cutoff_j_match}, we evaluate $\mathcal J_{\rm disp}$ and $\mathcal J_<$ on the same sheet. Their difference $\mathcal J_{\rm match}$ replaces the omitted loop $\mathcal J_>$ but need not reproduce it exactly.

With OPE omitted in the eliminated interval, the inverse in Eq.~\eqref{eq:cutoff_two_potential} becomes $(\mathcal D_0^{-1}-\mathcal J_>)^{-1}$. Substituting $\mathcal J_{\rm match}$ for $\mathcal J_>$ gives, for a contact interaction and a single bare state, respectively,
\begin{align}
 \mathcal C_{\rm eff}^{\rm disp}
 &=f\left(c^{-1}-\mathcal J_{\rm match}(s)\right)^{-1}f^{\mathsf T},\\
 \mathcal C_{\rm eff}^{\rm disp}
 &=\frac{ff^{\mathsf T}}{s-m_0^2-\mathcal J_{\rm match}(s)}.
 \label{eq:cutoff_dispersive_kernels}
\end{align}
For singular $c$, the contact kernel is $f(1-c\mathcal J_{\rm match}(s))^{-1}c f^{\mathsf T}$. For a single bare state, $\mathcal J_{\rm match}$ is a scalar and includes the bare couplings through $f$.

To see why the subtraction in Eq.~\eqref{eq:cutoff_j_match} is necessary, consider two successive short-range interactions. The kernel supplies $\mathcal J_{\rm match}$ and iteration over the retained interval supplies $\mathcal J_<$. Their sum is $\mathcal J_<+\mathcal J_{\rm match}=\mathcal J_{\rm disp}$. Using $\mathcal J_{\rm disp}$ itself in the kernel would count $\mathcal J_<$ twice. We still iterate $\mathcal B+\mathcal C_{\rm eff}^{\rm disp}$ in Eq.~\eqref{eq:PWE_energy_dependent_cutoff}, so OPE in the retained interval is included to all orders.

The high-energy behavior of the spectral function fixes the minimum number of subtractions for convergence. Changes in the spectral function far above the energy range of interest contribute an analytic function in that range. We can absorb its leading Taylor coefficients into $P_{n-1}$. A sharp upper limit on the dispersion integral would introduce a branch point if the spectral function were nonzero there.

For a contact interaction, a constant subtraction shifts $c^{-1}$, while a linear subtraction makes the inverse coupling energy dependent. For a single bare state, write the constant and linear terms as $a+b(s-s_0)$. Factoring $1-b$ out of the denominator gives a squared bare mass $(m_0^2+a-bs_0)/(1-b)$ and a rescaled vertex $f/\sqrt{1-b}$, provided $1-b>0$ in the real-coupling convention. Higher powers of $s$ require additional energy dependence.

For $s_{\min}<s<s_{\max}$, Eq.~\eqref{eq:cutoff_disc_match} and the dispersion relation imply that $\mathcal J_{\rm disp}$ and $\mathcal J_\Lambda$ have the same discontinuity across the physical cut. Their difference $\mathcal J_{\rm disp}-\mathcal J_\Lambda
=\mathcal J_{\rm match}-\mathcal J_>$ is therefore analytic
across the physical cut in this energy range. An open channel consisting of a spectator and a stable two-body bound state would require its own spectral contribution.

The approximation made here is justified when OPE in the eliminated interval has a small effect or when its effect can be absorbed into the short-range parameters over the energy range of interest. If OPE in that interval generates a nearby singularity, we must treat it explicitly.

\subsection{Thresholds and sheet convention}

The moving upper limit in Eq.~\eqref{eq:cutoff_j_less} introduces a nonanalyticity at the three-pion threshold even if the integrand is regular there. To see this, note that
\begin{equation}
 \Lambda_{\min}(s)
 =\frac{\sqrt{(s-9m_\pi^2)(s-m_\pi^2)}}{2\sqrt{s}}
 \propto (s-s_{\rm thr})^{1/2}.
\end{equation}
For $f_L(q)\propto q^L$ at small $q$ and a finite nonzero $\tau(\sigma_{\rm thr})$, the leading contribution from the regular part of $\tau$ is proportional to
\begin{equation}
 \int_0^{\Lambda_{\min}(s)}\dd q\,q^{2L+2}
 \propto \Lambda_{\min}^{2L+3}
 \propto (s-s_{\rm thr})^{L+3/2}.
\end{equation}
This half-integer power arises solely from the energy dependence of the integration endpoint.

The physical three-pion discontinuity has a different threshold behavior. The imaginary part of the $P$-wave $\rho$ propagator is proportional to $k^3$ near the two-pion threshold, where $k$ is the relative momentum of the two pions. Using $\sigma(s,\Lambda_{\min}(s))=4m_\pi^2$, we find
\begin{equation}
 k^2=\frac{\sigma_q-4m_\pi^2}{4}
 =\frac{\sqrt{s}}{2}
 \frac{\Lambda_{\min}^2-q^2}{E_{\Lambda_{\min}}+E_q}
 \simeq\frac{3}{4}\left(\Lambda_{\min}^2-q^2\right).
\end{equation}
Hence
\begin{equation}
 \operatorname{Im}\mathcal J_{<,L}^{\rm I}(s+i0)
 \propto
 \int_0^{\Lambda_{\min}}\dd q\,q^{2L+2}
 \left(\Lambda_{\min}^2-q^2\right)^{3/2}
 \propto (s-s_{\rm thr})^{L+3}.
\end{equation}
The dispersion integral with this spectral input generates a nonanalytic term proportional to
\begin{equation}
 (s-s_{\rm thr})^{L+3}
 \log\left(-\frac{s-s_{\rm thr}}{\mu^2}\right),
\end{equation}
where $\mu$ is an arbitrary reference mass and the physical $+i0$ prescription is understood.

The matching correction $\mathcal J_{\rm match}=\mathcal J_{\rm disp}-\mathcal J_<$ thus cancels the half-integer power generated by the moving endpoint and supplies the logarithmic term associated with the physical three-pion cut. In particular, this correction is itself nonanalytic at the three-pion threshold and cannot be reproduced exactly by a finite polynomial in $s$.

To specify the sheets, we change variables from $q$ to $\sigma=\sigma_q$. This reverses the integration limits. The point $q=0$ maps to $\sigma_{\max}(s)=(\sqrt{s}-m_\pi)^2$, while $q=\Lambda_{\min}(s)$ maps to $\sigma_{\rm thr}$. We define the weight $w_L$ and inverse map $q(s,\sigma)$ by
\begin{equation}
 w_L(s,\sigma)=\frac{q(s,\sigma) f_L(q(s,\sigma))^2}
 {4\sqrt{s}(2\pi)^3},\qquad
 q(s,\sigma)=\frac{\lambda^{1/2}(s,m_\pi^2,\sigma)}{2\sqrt{s}},
\end{equation}
where $\lambda$ is the Källén function defined below Eq.~\eqref{eq:kdeltaE}. We choose the branch that gives positive $q$ in the physical region. On the physical axis we integrate $w_L\tau$ from $\sigma_{\rm thr}$ to $\sigma_{\max}(s)$ to obtain $\mathcal J_{<,L}$.

For real $s>s_{\rm thr}$, the discontinuity across the three-pion cut is
\begin{equation}
 \operatorname{Disc}\mathcal J_{<,L}(s)
 =\mathcal J_{<,L}^+(s)-\mathcal J_{<,L}^-(s)
 =\int_{\sigma_{\rm thr}}^{\sigma_{\max}(s)}
 \dd\sigma\,w_L(s,\sigma)
 \left[\tau^+(\sigma)-\tau^-(\sigma)\right].
\end{equation}
Here $\mathcal J_{<,L}^\pm$ denote the boundary values on the upper and lower rims of the three-pion cut in $s$, and $\tau^\pm$ those on the corresponding rims of the two-pion cut in $\sigma$.

Continuing from the physical upper rim of the three-pion cut into the lower half of the $s$ plane takes us to the sheet we denote by $\mathrm{II}_\downarrow$. By construction, $\mathcal J_{\rm disp}$ and $\mathcal J_<$ have the same three-pion discontinuity. Since $\mathcal J_{X,L}^{\mathrm{II}_\downarrow}(s-i0)=\mathcal J_{X,L}^{\rm I}(s+i0)$ on the cut, both loops satisfy
\begin{equation}
 \mathcal J_{X,L}^{\mathrm{II}_\downarrow}(s)
 =\mathcal J_{X,L}^{\rm I}(s)+\Delta\mathcal J_{L,\downarrow}(s),
 \qquad X\in\{{\rm disp},<\},
 \label{eq:cutoff_sheet}
\end{equation}
where $\Delta\mathcal J_{L,\downarrow}(s)$ is the analytic continuation of $\operatorname{Disc}\mathcal J_{<,L}$ into the lower half of the $s$ plane,
\begin{equation}
 \Delta\mathcal J_{L,\downarrow}(s)
 =\int_{\sigma_{\rm thr}}^{\sigma_{\max}(s)}
 \dd\sigma\,w_L(s,\sigma)
 \left[\tau_{\rm II}(\sigma)-\tau_{\rm I}(\sigma)\right].
\end{equation}
Under this continuation, $\tau^+$ passes onto the second sheet in $\sigma$, while $\tau^-$ remains on the first sheet. Both functions are evaluated along the same path in the complex $\sigma$ plane, as illustrated in panel~(VI-b) of Fig.~\ref{fig:threshold_continuation}, with the integration running opposite to the direction of the arrow.

The common term $\Delta\mathcal J_{L,\downarrow}$ cancels in the difference $\mathcal J_{\rm match}=\mathcal J_{\rm disp}-\mathcal J_<$. Consequently, even when solving the IVU equation on the continued contour, we can evaluate the matching correction using only the first-sheet values of the two loops at the same complex $s$. Indeed,
\begin{equation}
 \mathcal J_<^{\mathrm{II}_\downarrow}
 +\left(\mathcal J_{\rm disp}^{\rm I}-\mathcal J_<^{\rm I}\right)
 =\mathcal J_{\rm disp}^{\mathrm{II}_\downarrow}.
\end{equation}

Let $\sigma_\rho$ be the position of the $\rho$ pole in $\tau_{\rm II}$. When $\sigma_{\max}(s)$ reaches $\sigma_\rho$, the continued discontinuity develops a complex $\pi\rho$ branch point at $\sqrt{s_\rho}=m_\pi+\sqrt{\sigma_\rho}$~\cite{Ceci:2011ae, Sadasivan:2021emk}. To find the threshold power, set $y=\sigma_{\max}(s)-\sigma$. Near this endpoint, $q$ is proportional to $\sqrt y$. For a simple pole and a finite nonzero limit of $f_L(q)/q^L$, the singular part of the integrand is therefore proportional at leading order to $y^{L+1/2}/(\sigma_{\max}(s)-\sigma_\rho-y)$. Unless another singularity coincides with the pole, the integral contains a term proportional to $(s-s_\rho)^{L+1/2}$.

Both continued loops inherit this term from $\Delta\mathcal J_{L,\downarrow}$, including the same jump when the contour passes on the other side of the pole. Their first-sheet values are regular near $s_\rho$. Thus $\mathcal J_{\rm match}$ is regular there, while the sum $\mathcal J_<+\mathcal J_{\rm match}$ retains the complex branch point on the continued sheet.

For the $\pi\rho$ input we checked numerically that the physical-axis discontinuities agree and that the moving-endpoint terms cancel for $L=0$ and $2$. Across the complex cut, the jump in each loop agrees with the contribution from the $\rho$-pole residue. On both sides of the cut, $\mathcal J_{\rm match}$ agrees with the difference of the first-sheet values.

\bibliographystyle{JHEP}
\bibliography{refs}
\end{document}